\documentclass{article}

\usepackage{float}
\PassOptionsToPackage{numbers, compress}{natbib}
\usepackage[final]{tackling_climate_workshop_style}

\usepackage[utf8]{inputenc}
\usepackage[T1]{fontenc}
\usepackage{hyperref}
\usepackage{url}
\usepackage{booktabs}
\usepackage{amsfonts}
\usepackage{amsmath}
\usepackage{amssymb}
\usepackage{bm}
\usepackage{nicefrac}
\usepackage{microtype}
\usepackage{graphicx}
\usepackage{tabularx}
\usepackage{multirow}

\graphicspath{{figures/}}

\title{Heat Resilience in Sight:\\Climate-Conditioned Thermal Affordance of Streetscapes Across Cities and Seasons}

\newlength{\authorwidth}
\newcommand{\authorcell}[1]{\makebox[\authorwidth][c]{#1}}
\author{%
  \authorcell{Sijie Yang} \\
  \authorcell{National University} \\
  \authorcell{of Singapore} \\
  \And
  \authorcell{Adrian Chong} \\
  \authorcell{National University} \\
  \authorcell{of Singapore} \\
  \And
  \authorcell{Pengyuan Liu} \\
  \authorcell{University of Glasgow} \\
  \AND
  \authorcell{Wenpei Li} \\
  \authorcell{National University} \\
  \authorcell{of Singapore} \\
  \And
  \authorcell{Xiaobing Wei} \\
  \authorcell{Ghent University} \\
  \And
  \authorcell{Jiatong Li} \\
  \authorcell{Tsinghua University} \\
  \AND
  \authorcell{Hongping Sun} \\
  \authorcell{NYU Shanghai} \\
  \authorcell{East China Normal} \\
  \authorcell{University} \\
  \And
  \authorcell{Daniela Res\'endiz Garc\'ia} \\
  \authorcell{National University} \\
  \authorcell{of Singapore} \\
  \And
  \authorcell{Filip Biljecki\thanks{Corresponding author: \texttt{filip@nus.edu.sg}}} \\
  \authorcell{National University} \\
  \authorcell{of Singapore} \\
}

\begin{document}
\raggedbottom
\maketitle

\begin{abstract}
Trees, shade, and urban form of streetscapes can reduce heat exposure and enhance outdoor thermal comfort, which has been proposed as thermal affordance, but whether this thermal affordance \emph{supply} is sufficient depends on local climate \emph{demand} across cities and seasons. Street-view imagery (SVI) models map thermal affordance through visual cues at scale, yet their scores are difficult to compare across climates. We present Heat Resilience in Sight (HRIS), a framework that maps monthly climate demand from the Universal Thermal Climate Index (UTCI) onto a 0--5 street thermal-affordance scale using a Hong Kong summer reference. Its indicator, streetscape heat resilience (SHR), is supply minus required affordance. Across 892{,}466 SVIs in eight cities, thermal affordance supply alone places Melbourne with Singapore and Hong Kong among the highest-scoring cities, and Cape Town last. SHR instead puts Singapore near the adequacy boundary year-round. Rio's demand is lower than Singapore's, but its lower supply still leaves a substantial shortfall, especially in southern summer. Cooler cities remain in surplus despite more modest supply. Under $+1.5$/$+2.5\,^\circ$C warming, tropical shortfalls widen. Seasonal SHR maps help planners identify where vegetation, shade, and heat-health interventions warrant closer study; a positive SHR is benchmark-relative and not evidence of adequate protection. Code is available at \url{https://github.com/Sijie-Yang/Heat-Resilience-In-Sight}.
\end{abstract}

\section{Introduction}

Street-view imagery (SVI) can map trees, shade, and other visible street features that constitute streetscape thermal affordance \emph{supply}, but a high thermal affordance score does not have the same effect everywhere. A streetscape that supplies enough protection in a temperate city may still expose pedestrians in a humid tropical one. Ranking cities by visual appearance of streetscape design alone therefore mixes two different questions: what protection the street features provide, and how much protection the local climate requires.

We introduce \textbf{Heat Resilience in Sight (HRIS)} as the framework that makes this comparison explicit, and \textbf{streetscape heat resilience (SHR)} as its indicator. HRIS keeps one image-based supply score across cities and maps each city-month's heat demand onto that score scale; SHR is the resulting margin. We contribute: (1) a climate-conditioned SHR margin using a shared Hong Kong summer reference; (2) an eight-city, twelve-month SHR assessment application covering 892{,}466 SVIs, with simple-indicator baselines; and (3) monthly SHR maps and street-level shortfall-cluster maps, plus warming tests that hold supply fixed. The result is a screening tool for urban planners deciding where detailed measurement and design work should begin.

\section{Background}

\paragraph{Meteorological exposure of urban heat.}
Outdoor heat depends on air temperature, humidity, wind, and radiant exchange. The Universal Thermal Climate Index (UTCI) combines these variables into a measure of human heat exposure \citep{jendritzky2012utci,brode2012operational}. It supports comparisons across weather conditions, but resolving radiation and airflow for every street requires measurements or simulations that remain costly at metropolitan scale \citep{johansson2014instruments,evola2020novel}. Multi-city UTCI modelling can compare summer exposure and warming sensitivity \citep{li2024sensitivity}, yet it describes the heat people face at an urban scale rather than what the streetscape supplies for heat resilience.

\paragraph{Thermal affordance --- contribution of streetscape elements to heat resilience.}
Street-view imagery provides scalable observations of trees, shade, sky, buildings, and traffic conditions \citep{biljecki2021street,li2022street,kang2020review}. These features have been related to hotter streets, outdoor comfort, surface temperature, seasonal patterns, microclimate, simulated UTCI, and heatwave vulnerability \citep{hu2024street,wei2023integrating,yu2024combining,fujiwara2024microclimate,yazicioglu2021streetscape,yang2025coupling,labdaoui2021street,yi2025cooler,urban2022using,kim2023heat}. These methods locate hot or vulnerable places, but usually combine local form and weather rather than comparing streetscape supply with climate demand.

\paragraph{The unresolved comparison.}

For adaptation planning, ``how hot is this street?'' and ``does its design provide enough protection for this climate?'' are different questions. Outdoor comfort and health risk vary by climate, season, and adaptation \citep{nikolopoulou2011outdoor,nicol2002adaptive,lai2020comprehensive, kovats2008heat,tan2010urban}; a visual thermal affordance score that is high in one city may therefore still be inadequate in another. A published image-based thermal affordance score can represent slowly changing supply without weather input \citep{yang2025thermal}. Taken together, prior work leaves no directly comparable margin between that stable street layer supply and monthly climate demand. HRIS fills this missing comparison: it retains one thermal affordance supply scale, defines an explicit climate demand-dependent threshold, and reports the gap between them.

\section{Method}

\paragraph{Streetscape thermal affordance supply.}
We use the published Thermal Comfort in Sight (TCIS) model \citep{yang2025thermal} to evaluate streetscape thermal affordance supply from SVI. For each image $I_i$, a ResNet-50 embedding $\mathbf f_i\in\mathbb R^{2048}$ is concatenated with $59$ min--max-scaled visual features $\tilde{\mathbf z}_i$ (semantic, object, colour, and scene). A two-stage network first predicts $19$ visual-perceptual indicator (VPI) heads $\hat{\mathbf v}_i$ from the concatenated representation and then a Visual Assessment of Thermal Affordance (VATA) score $\hat V_i\in[0,5]$. Both stages are multilayer perceptrons with ReLU and dropout $0.5$: $g_\theta$ is $2107{\to}1024{\to}512{\to}256{\to}19$ and $h_\phi$ is $2126{\to}512{\to}256{\to}1$:
\begin{align}
\hat{\mathbf v}_i &= g_\theta([\mathbf f_i;\tilde{\mathbf z}_i])\in\mathbb R^{19},\label{eq:vpi}\\
V_i\equiv\hat V_i &= h_\phi([\mathbf f_i;\tilde{\mathbf z}_i;\hat{\mathbf v}_i]).\label{eq:vata}
\end{align}
Training targets come from an online SVI visual-assessment survey in which $176$ Singapore residents chose which of two images better expressed each of 19 VPIs and VATA. For each attribute, TrueSkill treats a choice as a win--loss observation and aggregates all comparisons into latent image scores, mapped to $[0,5]$ as targets $\mathbf v_i^\star$ and $V_i^\star$ \citep{herbrich2006trueskill}. Both stages train jointly on a fixed $60$/$20$/$20$ training/validation/test split, minimising
\begin{equation}
\mathcal L=\frac{\alpha}{19N}\sum_i\|\hat{\mathbf v}_i-\mathbf v_i^\star\|_2^2+
\frac{1-\alpha}{N}\sum_i(\hat V_i-V_i^\star)^2,
\label{eq:loss}
\end{equation}
where $N$ is the number of training images and $\alpha$ is a learned mixing weight. For the deployed checkpoint, held-out MAE is $0.395$ ($R^{2}=0.724$), ahead of random-forest and elastic-net baselines. In a Singapore field check with 15 participants at 43 points, VATA alone explains outdoor comfort votes with adjusted $R^{2}=0.379$, rising to $0.889$ with heart rate, solar radiation, noise, and altitude \citep{yang2025thermal}; Appendix~\ref{appendix_model} records model architecture and the survey protocol.

\paragraph{Monthly climate demand.}
For each city, we obtain 2015--2024 hourly ERA5-Land fields at the city centre through Open-Meteo \citep{hersbach2020era5,munozsabater2021era5land}: air temperature, humidity, 10\,m wind, and shortwave, direct-normal, and diffuse radiation. For 10:00--17:00 local time we compute UTCI from simultaneous hourly values. Open-sun mean radiant temperature is $T_\mathrm{air}$ plus a standardised SolarCal increment for a standing pedestrian. This is a climatological proxy, not a street-canyon simulation. Daily UTCI is the daytime maximum. Monthly demand is the mean amount by which that maximum exceeds $26\,^\circ$C, the standard UTCI moderate-heat cut-off used only to construct $D$, not a planning or health threshold:
\begin{equation}
D_{c,m}=\frac{1}{N_{c,m}}\sum_{d\in m}\max(U_{c,d}-26,0),
\label{eq:demand}
\end{equation}
where $U_{c,d}$ is daytime-maximum UTCI for city $c$ on day $d$, and $N_{c,m}$ is the number of days in month $m$ \citep{brode2012operational}. Appendix~\ref{appendix_climate} records the solar assumptions.

\begin{figure}[H]
\centering
\vspace{-4pt}
\includegraphics[width=0.88\textwidth]{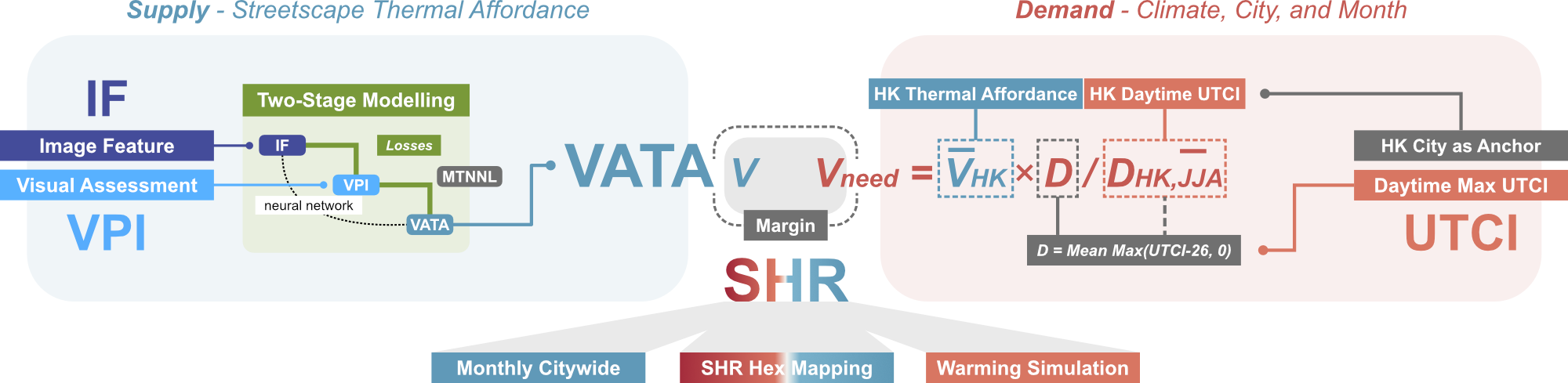}
\caption{HRIS framework: streetscape supply versus climate demand. SHR is the resulting margin.}
\label{fig:concept}
\vspace{-8pt}
\end{figure}

\paragraph{Comparing supply and demand.}
We use humid-subtropical Hong Kong (K\"oppen Cwa \citep{peel2007koppen}) as the reference, aligning its mean score $\bar V_{\rm HK}=1.732$ with June--August open-sun demand $\bar D_{\rm HK,JJA}=7.991$. This normative summer anchor avoids making training-city Singapore universal or diluting the reference with Hong Kong's cool winter. The required score and supply--demand margin are
\begin{equation}
V^{\rm need}_{c,m}=\bar V_{\rm HK}\frac{D_{c,m}}{\bar D_{\rm HK,JJA}},
\quad
{\rm SHR}_{c,m}=\bar V_c-V^{\rm need}_{c,m}.
\label{eq:shr}
\end{equation}
The zero-intercept mapping encodes no excess heat as no required affordance; Hong Kong fixes the slope. We test 18 variants spanning reference window, slope, and open-sun versus shaded demand (Appendix~\ref{appendix_robustness}). SHR is supply minus required affordance (Figure~\ref{fig:concept}); positive values exceed the benchmark and negative values mark shortfall. Within a city-month, $V^{\rm need}_{c,m}$ is spatially constant, so street-map variation comes only from $V_i$. Warming tests add $1.5$ or $2.5\,^\circ$C to air and radiant temperature while holding relative humidity, wind, and the solar radiant increment fixed.

\paragraph{Eight-city SHR application.}
We compute SHR for 892{,}466 Google Street View images across eight cities (Table~\ref{tab:cities}), subtracting the corresponding city-month requirement $V^{\rm need}_{c,m}$ from each predicted $V_i$. Street-level maps average image-level SHR within regular 800\,m hexagons. Appendix~\ref{appendix_results} provides full distributions, monthly weather results, quarterly maps, and continuous street-level SHR maps.

\section{Results}

\paragraph{Thermal affordance supply alone gives a potentially misleading city ranking.}
Singapore has the highest mean street thermal affordance score ($1.96$), followed by Melbourne ($1.86$) and Hong Kong ($1.73$); Cape Town is lowest ($1.20$). This supply ranking makes Melbourne appear almost equivalent to Singapore and Cape Town least resilient. Climate demand tells a different story: annual open-sun demand is $8.65$ in Singapore and $7.16$ in Rio, but only $1.67$ in Melbourne, $1.82$ in Cape Town, and $2.53$ in highland Johannesburg. Similar street thermal affordance scores therefore face very different demand. City means also hide local supply contrasts: Appendix~\ref{appendix_results} shows Cape Town's many low-supply streets and Melbourne's two thermal affordance score groups.

\begin{table}[H]
\caption{Eight-city application, ranked by 12-month-mean SHR.}
\label{tab:cities}
\centering
\scriptsize
\setlength{\tabcolsep}{2.8pt}
\renewcommand{\arraystretch}{0.9}
\begin{tabular}{l r c c c c c c c}
\toprule
\textbf{City} & \textbf{$n$} & $\bar V$ (supply) & $D$ ($^\circ$C) & $V^{\rm need}$ (demand) & \textbf{SHR} & \textbf{Inad.} & \textbf{+1.5$^\circ$C} & \textbf{+2.5$^\circ$C} \\
\midrule
Melbourne & 226{,}546 & 1.86 & 1.67 & 0.36 & $+1.50$ & 0.05 & $+1.39$ & $+1.31$ \\
New York & 54{,}377 & 1.41 & 1.94 & 0.42 & $+0.99$ & 0.14 & $+0.86$ & $+0.77$ \\
Tokyo & 175{,}515 & 1.46 & 2.33 & 0.51 & $+0.95$ & 0.16 & $+0.80$ & $+0.67$ \\
Hong Kong$^\dagger$ & 16{,}955 & 1.73 & 4.02 & 0.87 & $+0.86$ & 0.20 & $+0.55$ & $+0.31$ \\
Cape Town & 169{,}843 & 1.20 & 1.82 & 0.39 & $+0.81$ & 0.14 & $+0.65$ & $+0.51$ \\
Johannesburg & 172{,}225 & 1.35 & 2.53 & 0.55 & $+0.80$ & 0.20 & $+0.59$ & $+0.43$ \\
Singapore & 21{,}772 & 1.96 & 8.65 & 1.88 & $+0.08$ & 0.44 & $-0.38$ & $-0.71$ \\
Rio de Janeiro & 55{,}233 & 1.36 & 7.16 & 1.55 & $-0.19$ & 0.62 & $-0.53$ & $-0.78$ \\
\bottomrule
\end{tabular}

\vspace{-1pt}
{\scriptsize $\bar V$: VATA supply. $D$: UTCI $^\circ$C above 26. $V^{\rm need}$: $D$ on the VATA scale. SHR $=\bar V-V^{\rm need}$. Inad.: mean$_m\,\Pr(V_i<V^{\rm need})$. $^\dagger$HK JJA.}
\end{table}

\begin{figure}[H]
\centering
\vspace{-6pt}
\includegraphics[width=0.88\textwidth]{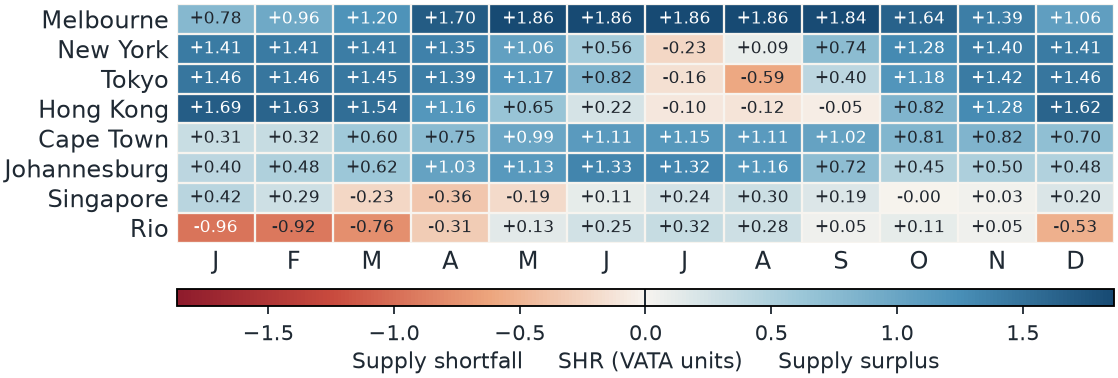}
\caption{Monthly citywide SHR. Red: supply below climate-adjusted demand.}
\label{fig:shr}
\vspace{-10pt}
\end{figure}

\begin{figure}[H]
\centering
\vspace{-4pt}
\includegraphics[width=0.88\textwidth]{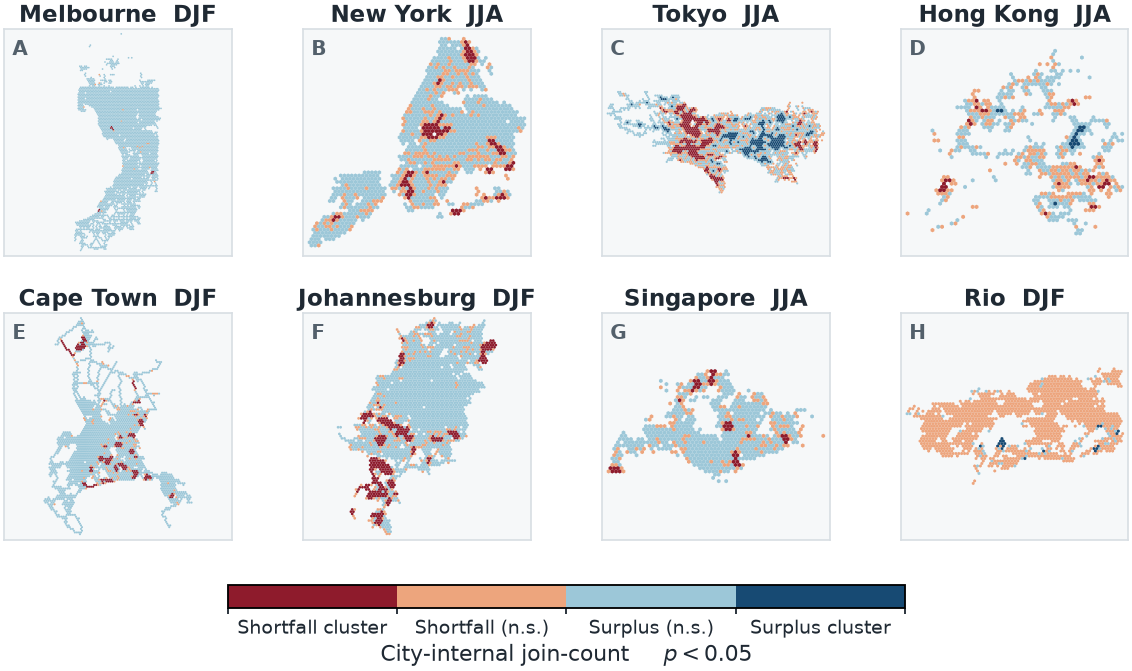}
\caption{Hottest-quarter shortfall clusters (JJA north; DJF south). Dark red/blue: significant same-class neighbours; light colours are not clustered. Tests are city-internal.}
\label{fig:lisa}
\vspace{-16pt}
\end{figure}

\paragraph{The supply--demand margin shows when and where streets fall short.}
Singapore's annual margin is $+0.08$, and its 12-month mean inadequate fraction is $44\%$ (Table~\ref{tab:cities}). Rio falls below the benchmark over the year ($-0.19$) and drops to $-0.96$ in January, when $88\%$ of views fall short (Figure~\ref{fig:shr}). Tokyo and New York also cross zero in July ($-0.16$ and $-0.23$), while Melbourne remains positive even in January ($+0.79$). Johannesburg and Cape Town have low image-based thermal affordance scores, but their lower demand keeps them above the benchmark. Across the 18 calibration variants, Melbourne, Johannesburg, Cape Town, Tokyo, New York, and Hong Kong remain in annual surplus; Singapore and Rio can change sign. Figure~\ref{fig:lisa} maps hottest-quarter shortfall clusters: Tokyo and Johannesburg show the clearest patches, Rio's DJF shortfalls are too widespread to count as clusters, and Melbourne has almost none. Appendix Figure~\ref{fig:planning} translates these clusters into indicative planting, shading, and protection strategies.

\begin{figure}[H]
\centering
\vspace{-4pt}
\includegraphics[width=0.88\textwidth]{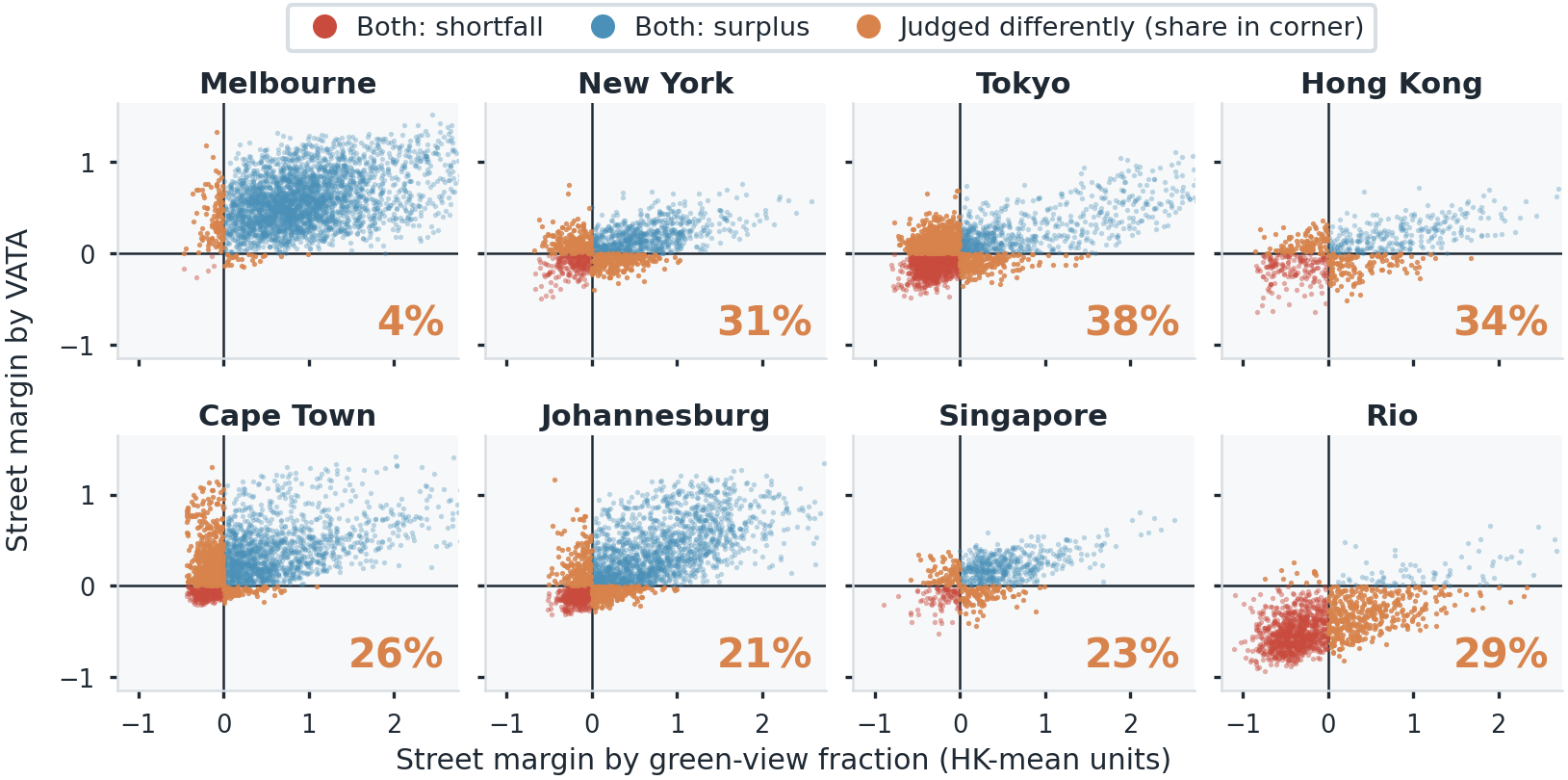}
\caption{Hottest-quarter street margins by VATA versus green-view fraction, through the same Hong Kong calibration. Each point is an 800\,m hexagon. Red: both indicators show shortfall; blue: both show surplus; orange: they disagree. The corner number is the orange share, i.e.\ streets that would be prioritised differently if green view replaced VATA.}
\label{fig:baselines}
\vspace{-10pt}
\end{figure}

\paragraph{Simple indicators match city averages but not streets.}
Green-view fraction and one minus sky fraction, calibrated the same way, rank cities like the thermal affordance score (Spearman $0.86$, $0.90$) but split on the tropics: green view keeps Singapore in surplus all year, the sky proxy puts it in shortfall for ten months, and both leave Rio in annual surplus (Appendix~\ref{appendix_baselines}). At street level the agreement breaks down. In the hottest quarter, outside Melbourne, green view judges $21$--$38\%$ of hexes differently from VATA (Figure~\ref{fig:baselines}), the sky proxy up to $56\%$, and the two simple indicators differ from each other on $24$--$62\%$. In New York, VATA and green view each flag about $30\%$ of hexes as short, yet on different streets. Disagreement does not show which indicator is right, but VATA is the only one fitted to residents' judgements and checked in the field (Appendix~\ref{appendix_baselines}).

\paragraph{Warming raises demand while supply stays fixed.}
Holding supply fixed, $+1.5\,^\circ$C raises demand and lowers Singapore's SHR from $+0.08$ to $-0.38$ and Rio's from $-0.19$ to $-0.53$; at $+2.5\,^\circ$C their SHR falls to $-0.71$ and $-0.78$. Hong Kong, Melbourne, Johannesburg, and Cape Town remain annually positive. These are stress tests, not forecasts.

\paragraph{Scope.} SHR is relative to a Hong Kong summer benchmark, so a positive value does not establish adequate heat protection. The supply score has a held-out error of $0.40$ score units, so annual margins smaller than this, such as Singapore's $+0.08$, mark cities near the benchmark rather than in clear surplus or deficit. Comfort labels exist only in Singapore, and $30\%$ of Johannesburg and $32\%$ of Cape Town views lie beyond Singapore's 95th-percentile image-feature distance (Appendix~\ref{appendix_robustness}). City-wide demand ignores local exposure; the open-sun and shaded demands bracket fully exposed and fully shaded streets. Many views were also captured in cool months (Appendix~\ref{appendix_baselines}). Shortfall maps are a first list for field measurement, not a verdict.

\paragraph{Next steps.} We will run the same pairwise survey in climatically contrasting panel cities, starting with Hong Kong, Tokyo, and Melbourne, and ask local planners to rate the shortfall maps against their own knowledge. These labels will support a climate-conditioned supply model: the frozen perceptual indicators become a shared representation, and a new aggregation head, conditioned on each city-month's climate, is trained across cities with a pairwise ranking loss and evaluated by leaving one city out. Open canopy-height and land-surface-temperature layers can add weak physical supervision where survey labels are sparse. We will also extend the panel beyond eight cities to cover more climate zones.

\label{main-end}

\clearpage

\begin{ack}
We thank our colleagues at the NUS Urban Analytics Lab for the discussions. This research is supported by NUS Research Scholarship (NUSGS-CDE DO IS AY22\&L GRSUR0600042), NUS Research Scholarship (RS IS CDE RSB wef 1Jan2026 GRSUR0600061), and the China Scholarship Council (CSC, No.~202606140062). This research is part of the projects
(i) Time series Street View Imagery - A new paradigm for urban sensing, which is supported by the Singapore Ministry of Education Academic Research Fund Tier 1; and
(ii) Spatial-temporal trends in usage \& perception of parks and green spaces, which is supported by the National Parks Board. Grammarly was used for grammar checking, and Anthropic's Claude models were used to assist with coding, code review, data analysis, figure preparation, and manuscript editing; all outputs were checked by the authors. The authors declare no competing interests.
\end{ack}

\bibliographystyle{unsrt}
\bibliography{Reference}

\appendix
\newpage
\section{TCIS label construction, model fitting, and inference}
\label{appendix_model}

\begin{figure}[H]
\centering
\includegraphics[width=\textwidth]{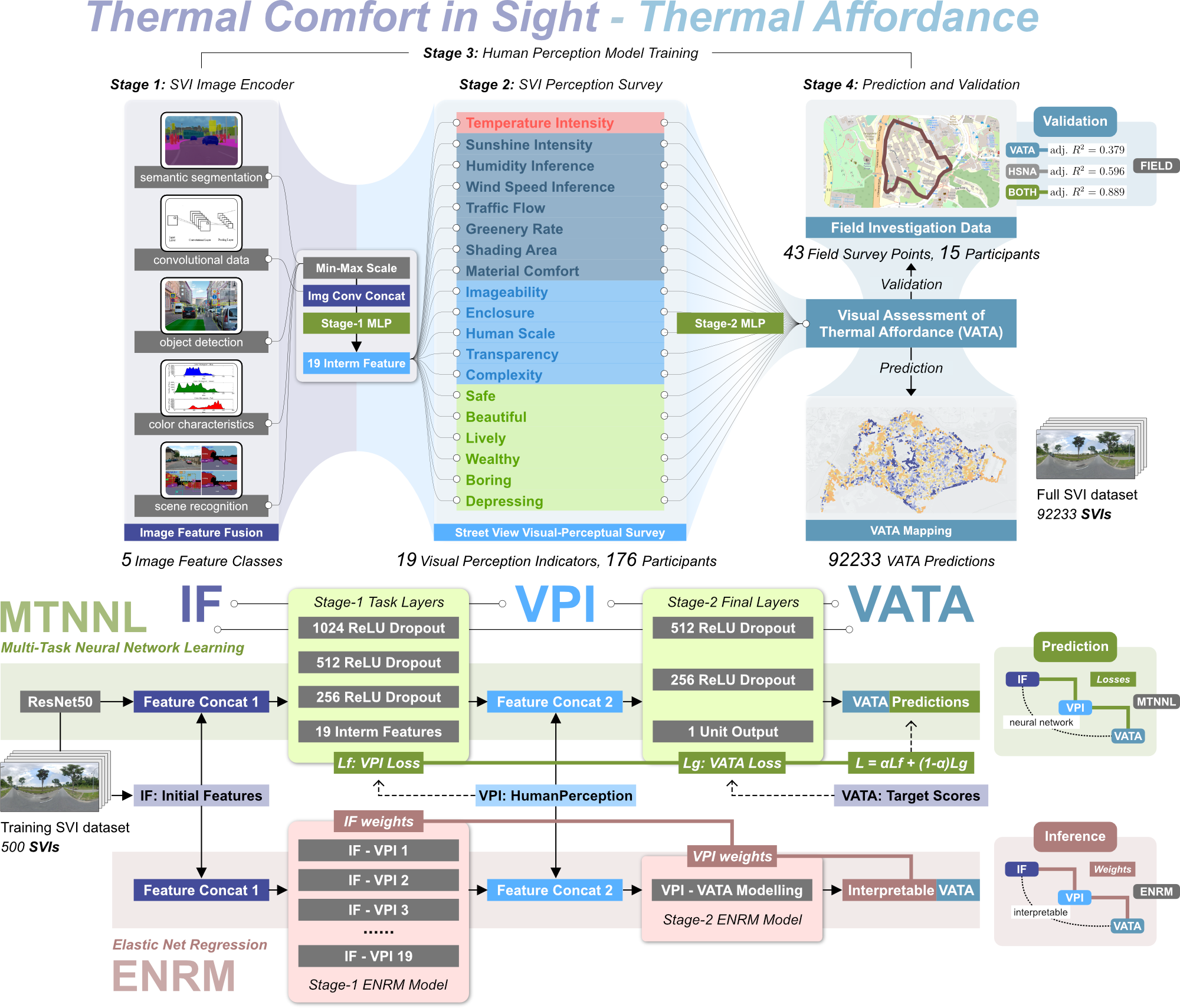}
\caption{TCIS workflow \citep{yang2025thermal}. Top: feature extraction, pairwise survey, and field validation. Middle: MTNNL predicts VPIs and VATA. Bottom: ENRM infers interpretable IF--VPI--VATA relationships. HRIS supply scores use the MTNNL prediction path.}
\label{fig:framework}
\end{figure}

The sampling frame, labelled set, training split, and deployment panel should not be conflated. The 92{,}233-image Singapore collection is only the survey sampling frame. Clustering yields 500 images for pairwise assessment; the fixed $60/20/20$ split partitions these labelled images for model fitting and evaluation.

TCIS fits two complementary models to these survey data. The \textbf{multi-task neural network learning model (MTNNL)} is the predictive path: Equations~\eqref{eq:vpi}--\eqref{eq:loss} jointly learn nonlinear IF$\rightarrow$VPI and IF+VPI$\rightarrow$VATA mappings. Its selected weights and training scaling are frozen to generate the $V_i$ supply scores used by HRIS. The \textbf{elastic net regression model (ENRM)} is the interpretable-inference path: it excludes the 2048-d convolutional embedding, uses 52 human-readable image features (IFs), and fits IF$\rightarrow$VPI followed by IF+VPI$\rightarrow$VATA regressions. For either ENRM stage,
\begin{equation}
\mathcal L_{\rm ENRM}(\boldsymbol\beta)=
\frac{1}{2N}\sum_i(y_i-\mathbf x_i^\top\boldsymbol\beta)^2+
\lambda_1\|\boldsymbol\beta\|_1+\lambda_2\|\boldsymbol\beta\|_2^2,
\label{eq:enrm}
\end{equation}
where the L1 term selects features and the L2 term stabilises coefficients under collinearity. ENRM coefficients identify which visible elements and perceptions are associated with VATA; ENRM is used for explanation rather than for the HRIS supply scores.

\begin{table}[H]
\caption{From pairwise labels to MTNNL prediction, ENRM inference, and HRIS deployment.}
\label{tab:protocol}
\centering
\footnotesize
\renewcommand{\arraystretch}{1.04}
\begin{tabular}{>{\raggedright\arraybackslash}p{0.22\textwidth}>{\raggedright\arraybackslash}p{0.72\textwidth}}
\toprule
\textbf{Stage} & \textbf{Exact setting} \\
\midrule
\multicolumn{2}{l}{\textit{Survey and target construction}} \\
Sampling frame & 92{,}233 Singapore SVI clustered into five streetscape types using 19 semantic fractions; 100 images per type give 500 surveyed images. \\
Pairwise survey & 176 long-term Singapore residents; 3{,}168 pairwise comparisons per attribute. \\
Targets & TrueSkill aggregates comparisons for each image over 20 iterations and maps scores to $[0,5]$: a 19-dimensional VPI target $\mathbf v_i^\star$ and scalar VATA target $V_i^\star$ \citep{herbrich2006trueskill}. \\
\addlinespace[2pt]
\multicolumn{2}{l}{\textit{MTNNL: predictive modelling}} \\
Inputs & 2048-d ResNet-50 embedding plus 59 measured features: 19 Cityscapes fractions, 11 COCO counts, 12 colour/texture descriptors, and 17 Places365 probabilities \citep{zhou2017places}. \\
Stage 1: VPIs & $2107\rightarrow1024\rightarrow512\rightarrow256\rightarrow19$; ReLU and dropout $0.5$. \\
Stage 2: VATA & Concatenates the 2107 inputs with 19 predicted VPIs: $2126\rightarrow512\rightarrow256\rightarrow1$; ReLU and dropout $0.5$. \\
Optimisation & Joint loss in Eq.~\eqref{eq:loss}; fixed 60/20/20 split of the 500 labelled images, seed 42; Adam $10^{-4}$; batch 8; 40 epochs; horizontal flip and colour jitter; best validation checkpoint. \\
\addlinespace[2pt]
\multicolumn{2}{l}{\textit{ENRM: interpretable inference}} \\
Inputs & 52 interpretable IFs, excluding the convolutional embedding; the same 19 VPI and VATA survey targets. \\
Stage 1: IF$\rightarrow$VPI & Nineteen elastic-net regressions relate the 52 IFs to the 19 VPIs. \\
Stage 2: IF+VPI$\rightarrow$VATA & One elastic-net regression relates 52 IFs plus 19 VPIs (71 predictors) to VATA; Eq.~\eqref{eq:enrm} combines feature selection and collinearity control. \\
Inference result & Coefficient signs and magnitudes expose IF--VPI--VATA pathways; the two-stage model achieves adjusted $R^2=0.744$ \citep{yang2025thermal}. \\
\addlinespace[2pt]
\multicolumn{2}{l}{\textit{Evaluation and HRIS deployment}} \\
Online hold-out & Released checkpoint (SHA-256 \texttt{2d58e1d9\ldots}) on the fixed 100-image test split: MAE 0.395, RMSE 0.504, $R^2=0.724$. The 90 test images also scored by the deployment pipeline give MAE 0.382, RMSE 0.492. An earlier TCIS training run reported MAE 0.196 \citep{yang2025thermal}; every number here refers to the deployed checkpoint. \\
Field check & 15 participants at 43 NUS survey points: raw VATA versus comfort adjusted $R^2=0.379$; VATA+HSNA (heart rate, solar, noise, altitude) adjusted $R^2=0.889$ \citep{yang2025thermal}. \\
Eight-city deployment & MTNNL only; no retraining or non-Singapore labels. Frozen weights and scaling are applied to 892{,}466 aligned $1024\times512$ Google Street View images, sampled at fixed road intervals with road-aligned headings; capture metadata span August 2007--November 2025. \\
\bottomrule
\end{tabular}
\end{table}

\begin{table}[H]
\caption{Supply-score models on the same fixed 100-image test split (TCIS Code 4). The two-stage network is the deployed model.}
\label{tab:mlbase}
\centering
\scriptsize
\begin{tabular}{l c c c}
\toprule
\textbf{Model} & \textbf{MAE} & \textbf{RMSE} & $R^2$ \\
\midrule
Decision tree & 0.766 & 0.940 & 0.042 \\
$k$-nearest neighbours & 0.706 & 0.867 & 0.186 \\
Support vector regression & 0.649 & 0.805 & 0.299 \\
Elastic net (ENRM) & 0.497 & 0.624 & 0.578 \\
Random forest & 0.450 & 0.574 & 0.643 \\
\textbf{Two-stage network (MTNNL)} & \textbf{0.395} & \textbf{0.504} & \textbf{0.724} \\
\bottomrule
\end{tabular}
\end{table}

\clearpage
\section{Additional eight-city results}
\label{appendix_results}

\begin{figure}[H]
\centering
\includegraphics[width=\textwidth]{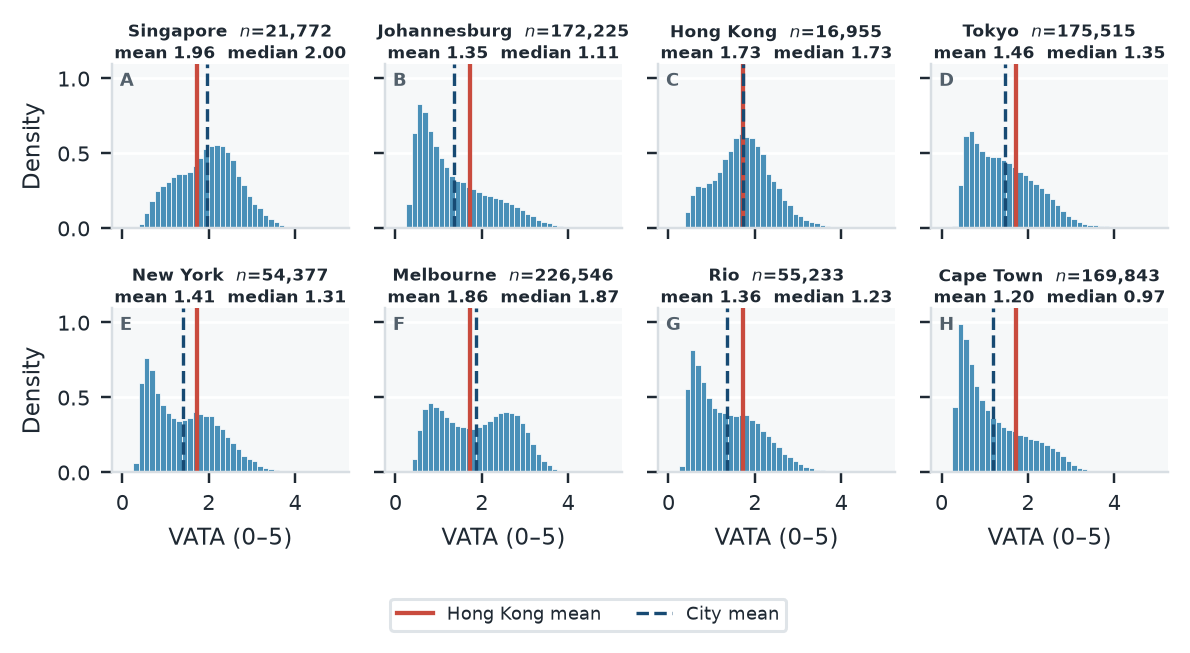}
\caption{Eight-city VATA densities. Solid: Hong Kong mean; dashed: city mean.}
\label{fig:dist}
\end{figure}

\begin{figure}[H]
\centering
\includegraphics[width=\textwidth]{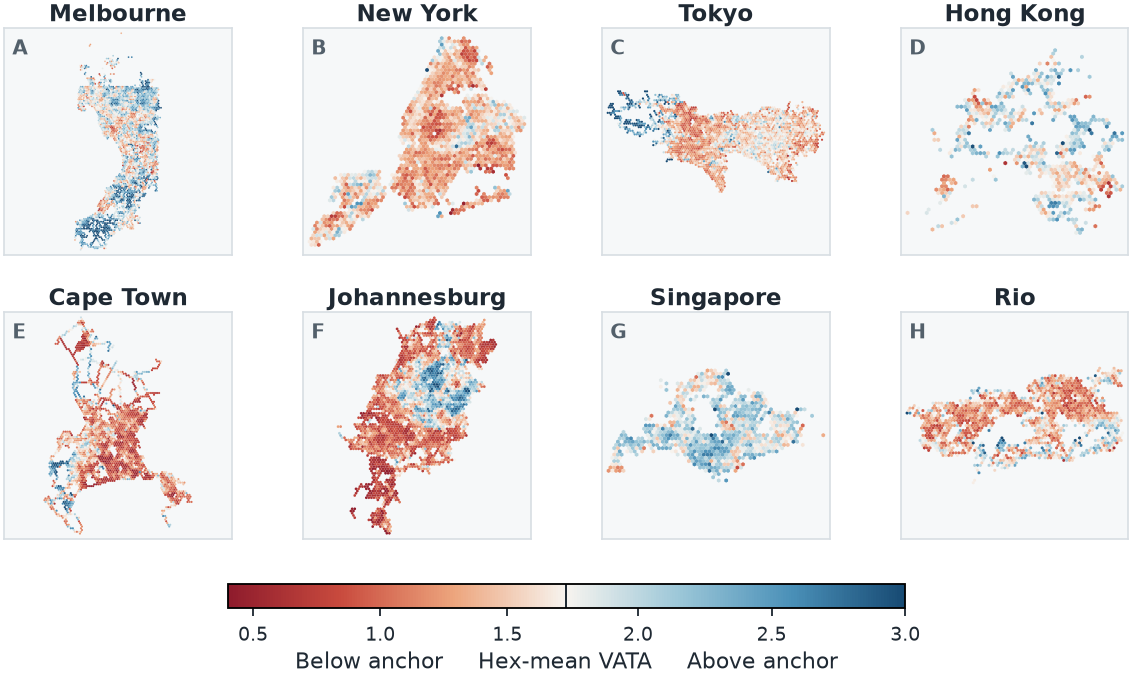}
\caption{Hex-mean VATA on a shared colour scale centred at the Hong Kong mean.}
\label{fig:vmaps}
\end{figure}

\begin{figure}[H]
\centering
\includegraphics[width=\textwidth]{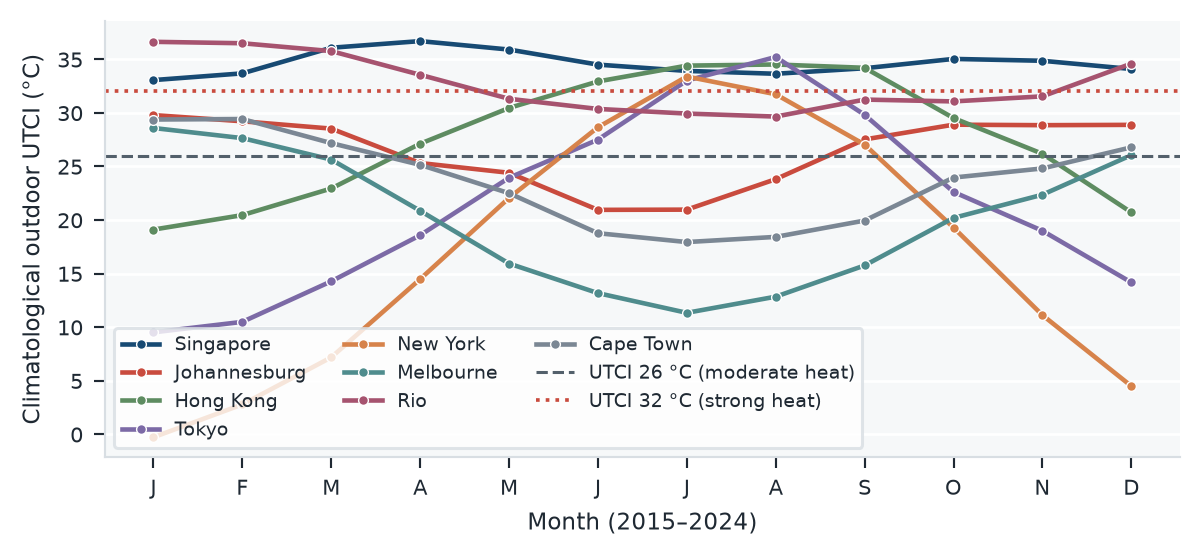}
\caption{Monthly mean of daytime-maximum open-sun UTCI, 2015--2024.}
\label{fig:utci}
\end{figure}

\begin{figure}[H]
\centering
\includegraphics[width=\textwidth]{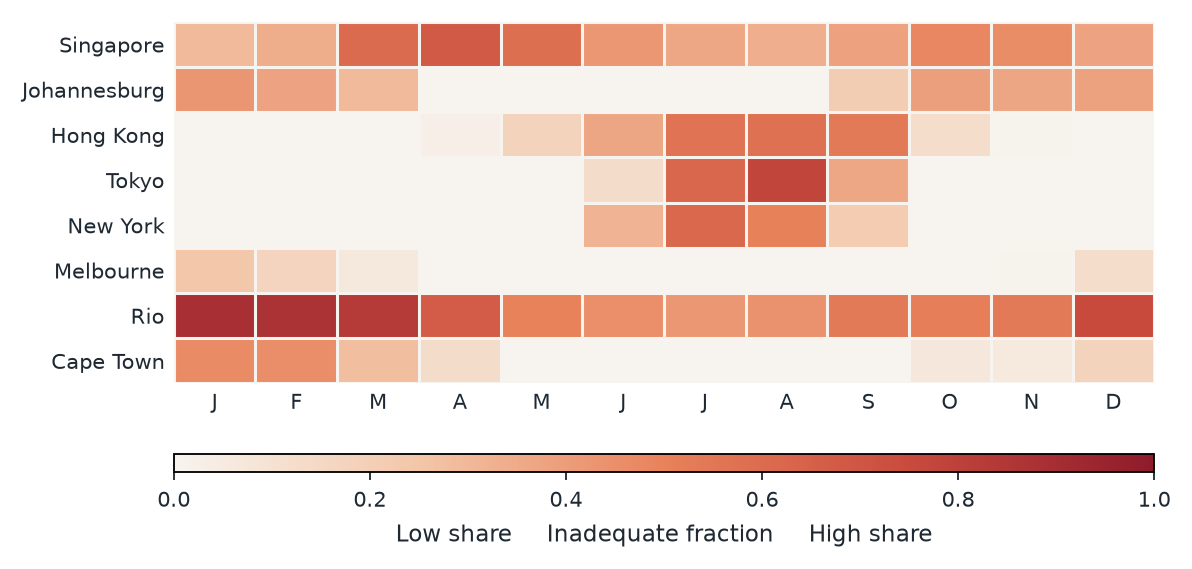}
\caption{Share of views with supply below monthly climate-conditioned demand.}
\label{fig:inad}
\end{figure}

\begin{figure}[H]
\centering
\includegraphics[width=\textwidth]{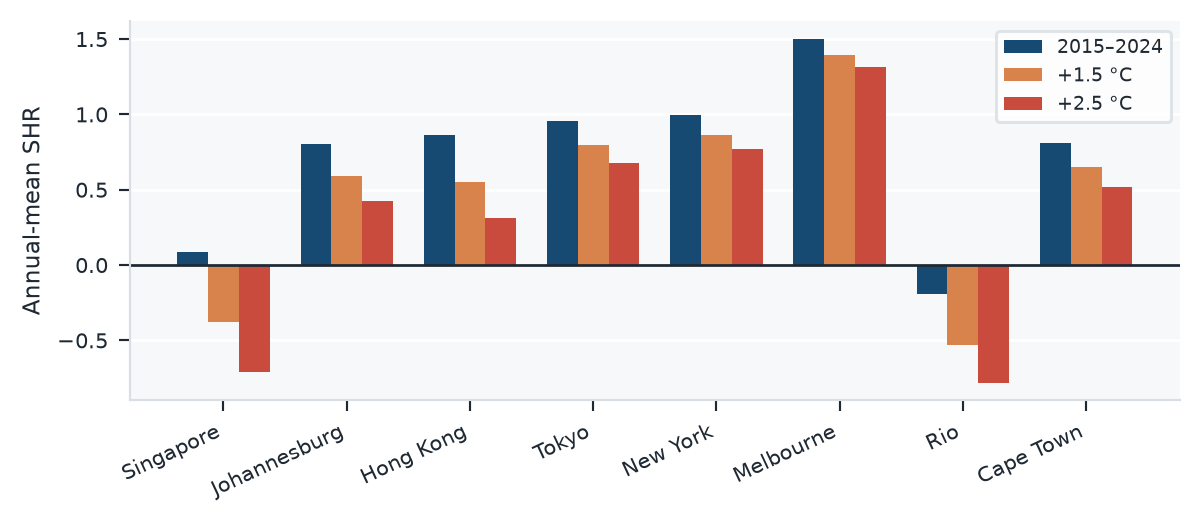}
\caption{Annual-mean SHR under present climate and warming tests.}
\label{fig:warm}
\end{figure}

\begin{figure}[H]
\centering
\includegraphics[width=\textwidth]{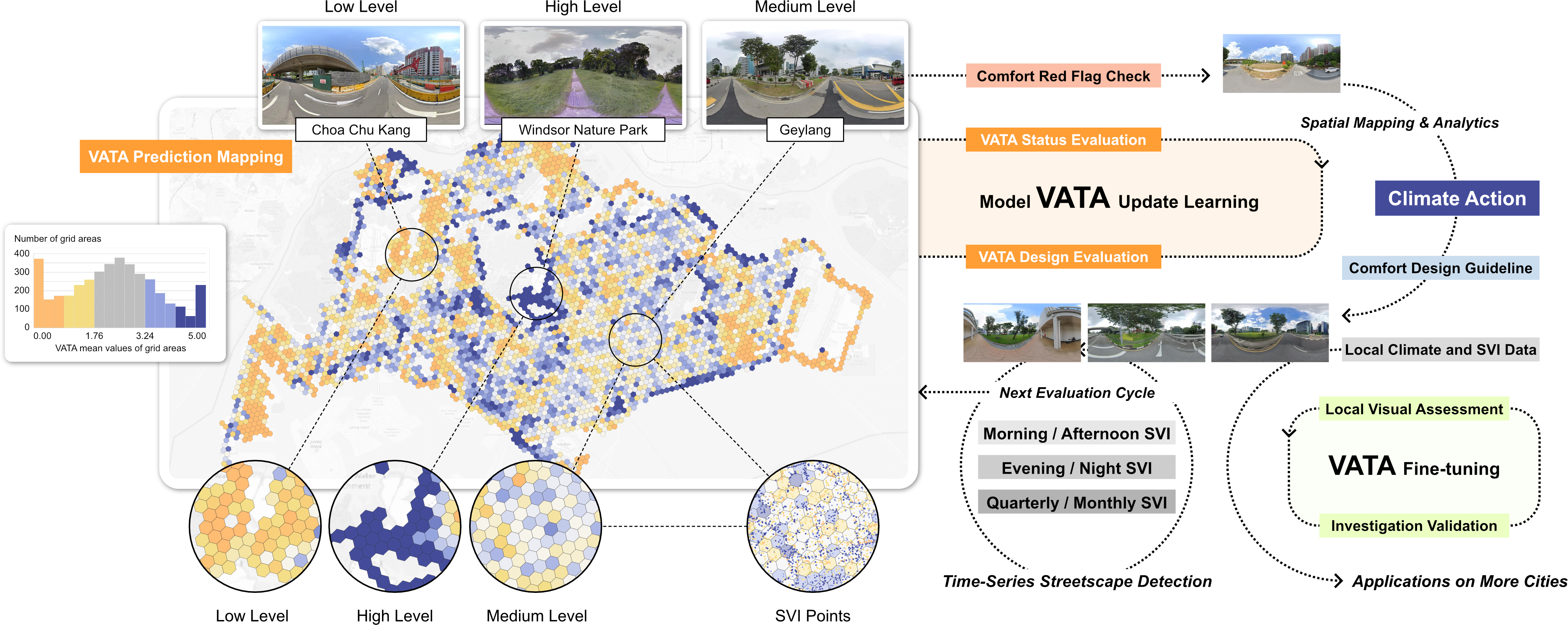}
\caption{Original TCIS Singapore VATA map after climate screening.}
\label{fig:mapping}
\end{figure}

Figures~\ref{fig:dist} and~\ref{fig:vmaps} describe supply only: distributions and hex maps share one axis and one colour scale anchored at the Hong Kong mean, so Cape Town reads low-supply and Singapore high-supply without any climate input. Figures~\ref{fig:utci} and~\ref{fig:inad} add the demand side by month, Figure~\ref{fig:warm} summarises the warming stress tests, and Figure~\ref{fig:mapping} shows the original TCIS intra-city Singapore product that follows climate screening.

\begin{figure}[H]
\centering
\includegraphics[width=\textwidth]{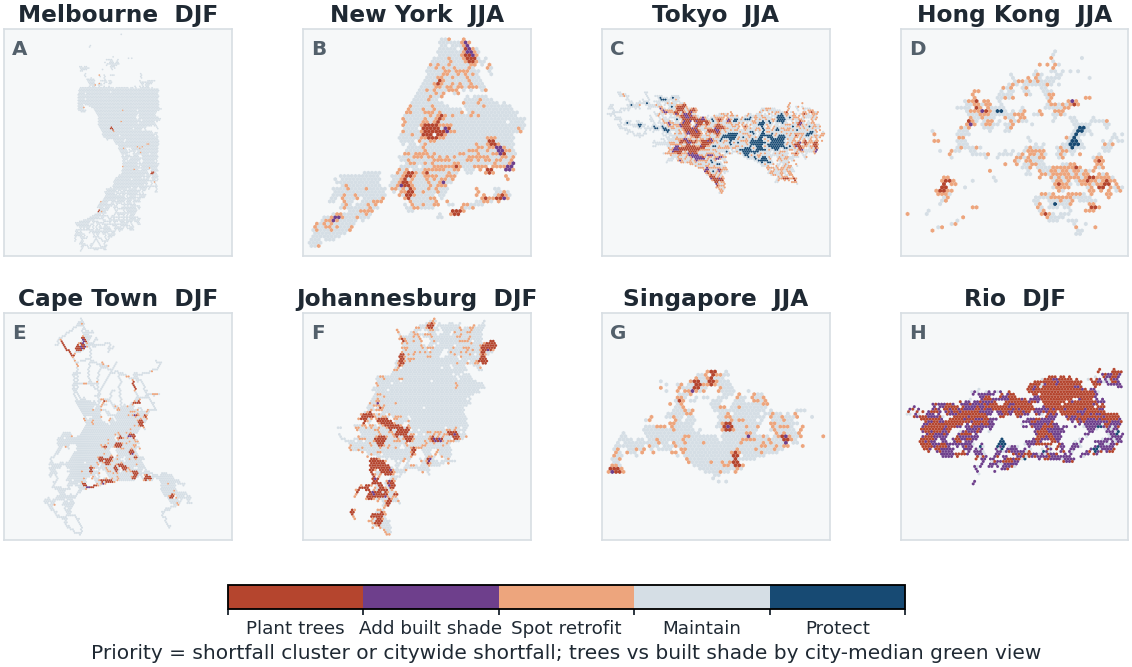}
\caption{Indicative hottest-quarter planning strategies (JJA north; DJF south), derived from the shortfall clusters in Figure~\ref{fig:lisa}. Priority hexes are significant shortfall clusters, or every shortfall hex where shortfall covers at least half the city (Rio). Priority hexes below the city-median green-view fraction are marked for tree planting, the rest for built shade. Surplus clusters are marked for protection.}
\label{fig:planning}
\end{figure}

\begin{figure}[H]
\centering
\includegraphics[width=\textwidth]{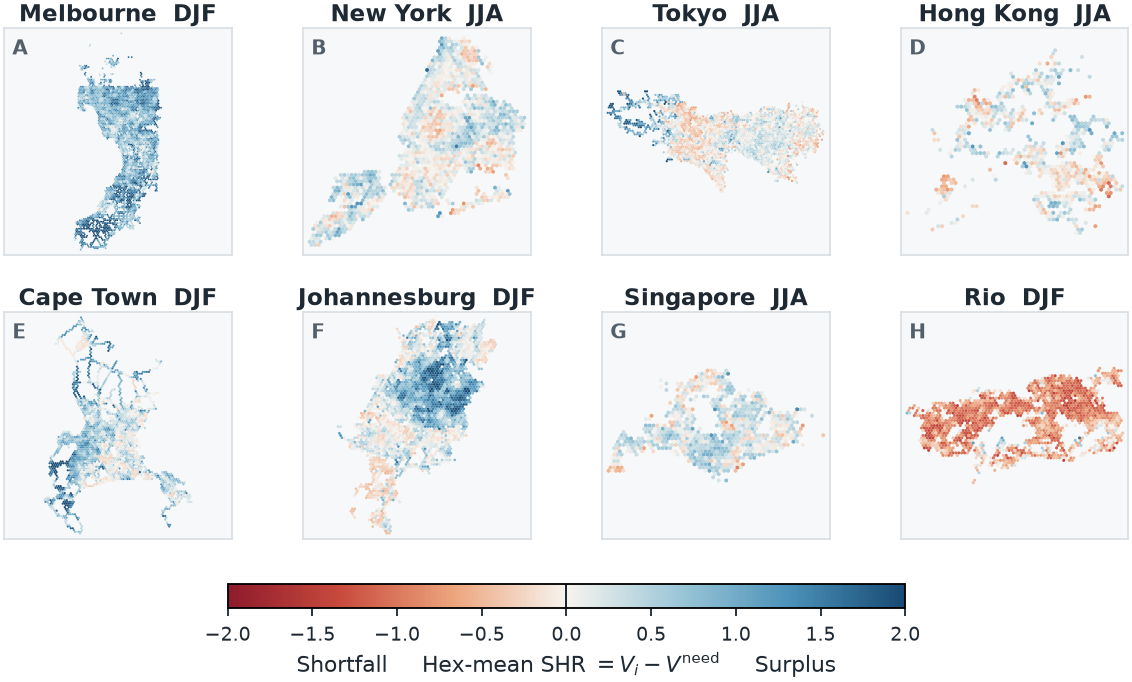}
\caption{Hottest-quarter street-level SHR (JJA north; DJF south) on the same 800\,m hexes as Figure~\ref{fig:lisa}. Red: shortfall; within-city spatial variation comes from $V_i$.}
\label{fig:smaps}
\end{figure}

Figure~\ref{fig:smaps} repeats the hottest-quarter calculation as continuous hex-mean SHR. The main-text cluster map (Figure~\ref{fig:lisa}) instead flags hexes whose neighbours are the same class more often than the city shortfall rate would produce. A hex is a shortfall if mean SHR $<0$. Neighbours are the six adjacent hexes; cities are never pooled, so the null is each city's own rate rather than an eight-city mean. The local test is a one-sided hypergeometric join-count at $p<0.05$. Table~\ref{tab:lisa} reports the shortfall share and global Moran's $I$ on that binary field. Figure~\ref{fig:planning} maps these classes to indicative strategies. A hex is a priority when it is a significant shortfall cluster, or when it is any shortfall hex in a city where at least $50\%$ of hexes fall short; only Rio meets that condition. Priority hexes with green-view fraction below the city median are marked for tree planting, and the others, already green yet still short, for built shade such as canopies or covered walkways. Other shortfall hexes are spot retrofits, significant surplus clusters are to be protected, and the remaining hexes are maintained. These rules are screening heuristics, not designs.

\begin{table}[H]
\caption{Hottest-quarter join-count summary for Figure~\ref{fig:lisa}. Shortfall hex: mean SHR $<0$. Clustered shortfall: significant shortfall neighbours at $p<0.05$. $I$: Moran's $I$ on the binary shortfall field.}
\label{tab:lisa}
\centering
\scriptsize
\begin{tabular}{l l r c c c}
\toprule
\textbf{City} & \textbf{Quarter} & \textbf{Hexes} & \textbf{Shortfall} & \textbf{Clustered} & \textbf{$I$} \\
\midrule
Melbourne & DJF & 3{,}229 & 0.01 & 0.00 & 0.15 \\
New York & JJA & 1{,}385 & 0.31 & 0.07 & 0.33 \\
Tokyo & JJA & 2{,}461 & 0.41 & 0.14 & 0.40 \\
Hong Kong & JJA & 672 & 0.44 & 0.04 & 0.30 \\
Cape Town & DJF & 2{,}285 & 0.15 & 0.08 & 0.43 \\
Johannesburg & DJF & 2{,}468 & 0.26 & 0.13 & 0.50 \\
Singapore & JJA & 744 & 0.26 & 0.06 & 0.27 \\
Rio de Janeiro & DJF & 1{,}394 & 0.93 & 0.00 & 0.18 \\
\bottomrule
\end{tabular}
\end{table}

\clearpage
\section{Subfeatures of IF datasets in VATA modelling}
\label{appendix_subfeatures}

    \begin{table}[!ht]
        \caption{Main sub-features applied for modelling and analytics.}
        \label{method_features}
        \centering
        \fontsize{7.5}{9}\selectfont
        \begin{tabularx}{\textwidth}{p{3cm} p{0.5cm} p{2cm} >{\arraybackslash}p{7cm}}
            \toprule
            \textbf{Visual Feature Type} & {} & \textbf{Sub-feature} & \textbf{Definition} \\
            \midrule
            \textbf{Semantic Segmentation $P_i$} & & \\
                \cmidrule(lr){3-3} \cmidrule(lr){4-4}
                    \phantom{aa} \multirow[t]{3}{*}{Built Env Element} & \multirow[t]{3}{*}{$P_{i-B}$} & $_{B1}$ building & The proportion of building structures like houses and offices.\\
                    {} & {} & $_{B2}$ wall & The proportion of wall, vertical barriers made of concrete.\\
                    {} & {} & $_{B3}$ fence & The proportion of fences, barriers made of wood or metal.\\
                \cmidrule(lr){3-3} \cmidrule(lr){4-4}
                    \phantom{aa} \multirow[t]{3}{*}{Transport Element} & \multirow[t]{3}{*}{$P_{i-T}$} & $_{T1}$ road & The proportion of roads, paved pathways for vehicular traffic. \\
                    {} & {} & $_{T2}$ traffic\_infra & The proportion of poles, traffic lights, and traffic signs.\\
                    {} & {} & $_{T3}$ vehicle &  The proportion of cars, trucks, buses, motorcycles, and trains. \\
                \cmidrule(lr){3-3} \cmidrule(lr){4-4}
                    \phantom{aa} \multirow[t]{3}{*}{Nature Element} & \multirow[t]{3}{*}{$P_{i-N}$} & $_{N1}$ sky & The proportion of sky in the image. \\
                    {} & {} & $_{N2}$ vegetation & The proportion of plants, trees, and bushes. \\
                    {} & {} & $_{N3}$ terrain & The proportion of terrain, ground features like soil or rocks. \\
                \cmidrule(lr){3-3} \cmidrule(lr){4-4}
                    \phantom{aa} \multirow[t]{3}{*}{Human-scale Element} & \multirow[t]{3}{*}{$P_{i-H}$} & $_{H1}$ person & The proportion of people walking or standing. \\
                    {} & {} & $_{H2}$ sidewalk & The proportion of pathways for pedestrians. \\
                    {} & {} & $_{H3}$ bicycle\_rider & The proportion of bicycles and riders. \\
                \cmidrule(lr){1-4}
            \textbf{Object Detection $A_i$} & & \\
                \cmidrule(lr){3-3} \cmidrule(lr){4-4}
                    \phantom{aa} \multirow[t]{3}{*}{Infrastructure Object} & \multirow[t]{3}{*}{$A_{i-I}$} & $_{I1}$ traffic\_light & Number of traffic lights detected in the image.\\
                    {} & {} & $_{I2}$ stop\_sign & Number of stop signs detected in the image.\\
                    {} & {} & $_{I3}$ fire\_hydrant & Number of fire hydrants detected in the image.\\
                \cmidrule(lr){3-3} \cmidrule(lr){4-4}
                    \phantom{aa} \multirow[t]{4}{*}{Vehicular Object} & \multirow[t]{4}{*}{$A_{i-V}$} & $_{V1}$ car & Number of cars detected in the image. \\
                    {} & {} & $_{V2}$ bus & Number of buses detected in the image.\\
                    {} & {} & $_{V3}$ truck & Number of trucks detected in the image. \\
                    {} & {} & $_{V4}$ motorcycle & Number of motorcycles detected in the image. \\
                \cmidrule(lr){3-3} \cmidrule(lr){4-4}
                    \phantom{aa} \multirow[t]{3}{*}{Human-scale Object} & \multirow[t]{3}{*}{$A_{i-H}$} & $_{H1}$ person & Number of persons detected in the image. \\
                    {} & {} & $_{H2}$ bench & Number of benches detected in the image. \\
                    {} & {} & $_{H3}$ bicycle\_rider & Number of bicycles and riders detected in the image. \\
                \cmidrule(lr){1-4}
            \textbf{Pixel Feature $C_i$} & & \\
                \cmidrule(lr){3-3} \cmidrule(lr){4-4}
                    \phantom{aa} \multirow[t]{3}{*}{Pixel Detail Complexity} & \multirow[t]{3}{*}{$C_{i-D}$} & $_{D1}$ sharpness & A measure of the texture clarity of the image.\\
                    {} & {} & $_{D2}$ entropy & A measure of the texture randomness within the image.\\
                    {} & {} & $_{D3}$ canny\_edge & The ratio of edge pixels to overall pixels in the image.\\
                \cmidrule(lr){3-3} \cmidrule(lr){4-4}
                    \phantom{aa} \multirow[t]{6}{*}{Pixel Aesthetic Vibrancy} & \multirow[t]{6}{*}{$C_{i-A}$} & $_{A1}$ colorfulness & An indicator of the richness and variety of colors in the image. \\
                    {} & {} & $_{A2}$ hue\_std & The standard deviation of the hue values in the image.\\
                    {} & {} & $_{A3}$ saturation\_std &  The standard deviation of the saturation values in the image. \\
                    {} & {} & $_{A4}$ lightness\_std &  The standard deviation of the lightness values in the image. \\
                    {} & {} & $_{A5}$ contrast & The intensity difference between the light and dark areas. \\
                    {} & {} & $_{A6}$ image\_variance & The variance of the pixel values in the grayscale image. \\
                \cmidrule(lr){3-3} \cmidrule(lr){4-4}
                    \phantom{aa} \multirow[t]{3}{*}{Pixel Average Perception} & \multirow[t]{3}{*}{$C_{i-P}$} & $_{P1}$ hue & The average hue value of the pixels in the image. \\
                    {} & {} & $_{P2}$ saturation & The average saturation value of the pixels in the image. \\
                    {} & {} & $_{P3}$ lightness & The average lightness value of the pixels in the image. \\
                \cmidrule(lr){1-4}
            \textbf{Scene Recognition $S_i$} & & \\
                \cmidrule(lr){3-3} \cmidrule(lr){4-4}
                    \phantom{aa} \multirow[t]{3}{*}{Commercial Scene} & \multirow[t]{3}{*}{$S_{i-B}$} & $_{B1}$ downtown & Probability of the image being central business district.\\
                    {} & {} & $_{B2}$ office\_building & Probability of the image being building used for business or work.\\
                \cmidrule(lr){3-3} \cmidrule(lr){4-4}
                    \phantom{aa} \multirow[t]{3}{*}{Residential Scene} & \multirow[t]{3}{*}{$S_{i-R}$} & $_{R1}$ apartment & Probability of the image being outdoor view of apartments.\\
                    {} & {} & $_{R2}$ neighborhood & Probability of the image being area with houses and apartments.\\
                    {} & {} & $_{R3}$ food\_court & Probability of the image being dining area with multiple eateries.\\
                \cmidrule(lr){3-3} \cmidrule(lr){4-4}
                    \phantom{aa} \multirow[t]{4}{*}{Transportation Scene} & \multirow[t]{4}{*}{$S_{i-T}$} & $_{T1}$ parking\_lot & Probability of the image being area for parking vehicles.\\
                    {} & {} & $_{T2}$ driveway & Probability of the image being private road leading to a house\\
                    {} & {} & $_{T3}$ highway & Probability of the image being main road for fast travel.\\
                \cmidrule(lr){3-3} \cmidrule(lr){4-4}
                    \phantom{aa} \multirow[t]{4}{*}{Public Space Scene} & \multirow[t]{4}{*}{$S_{i-P}$} & $_{P1}$ plaza & Probability of the image being open public square.\\
                    {} & {} & $_{P2}$ market/outdoor & Probability of the image being outdoor market for shopping.\\
                    {} & {} & $_{P3}$ campus & Probability of the image being grounds of a university or college.\\
                    {} & {} & $_{P4}$ promenade & Probability of the image being public area for walking.\\
                \cmidrule(lr){3-3} \cmidrule(lr){4-4}
                    \phantom{aa} \multirow[t]{4}{*}{Nature and Park Scene} & \multirow[t]{4}{*}{$S_{i-N}$} & $_{N1}$ field/wild & Probability of the image being natural open land.\\
                    {} & {} & $_{N2}$ forest\_path & Probability of the image being path through a forest.\\
                    {} & {} & $_{N3}$ forest\_leaf & Probability of the image being forest with broadleaf trees.\\
                    {} & {} & $_{N4}$ park & Probability of the image being public green area.\\
                \cmidrule(lr){3-3} \cmidrule(lr){4-4}
                    \phantom{aa} \multirow[t]{2}{*}{Construction Scene} & \multirow[t]{2}{*}{$S_{i-C}$} & $_{C1}$ construction & Probability of the image being where buildings are being built.\\
                    {} & {} & $_{C2}$ industrial\_area & Probability of the image being industrial factory area.\\
            \bottomrule
        \end{tabularx}
    \end{table}

\section{Online SVI visual assessment survey}
\label{appendix_survey}

From 92{,}233 Singapore street views we ran $k$-means on the 19 semantic fractions and obtained five streetscape types. One hundred images were drawn from each type. The survey scores VATA and 19 VPIs (Table~\ref{method_question}), giving 19 intermediate outputs plus the VATA scalar. TrueSkill was run for 20 iterations on 3{,}168 pairwise outcomes per indicator \citep{herbrich2006trueskill}. Scores were mapped to $[0,5]$ with working $\mathrm{std}=1$. Training-time image augmentation is horizontal flip and colour jitter.

\begin{table}[!ht]
  \caption{VPIs and prompts in the online SVI survey.}
  \label{method_question}
  \centering
  \footnotesize
  \begin{tabularx}{\textwidth}{p{0.45\textwidth} p{0.5\textwidth}}
      \toprule
      \textbf{Visual-Perceptual Indicator (VPI)} & \textbf{Question} \\
      \midrule
      \textbf{\textit{Thermal Affordance Assessment}} & \multirow{2}{=}{Which street view do you perceive as having a more comfortable outdoor thermal environment for you?} \\
      Visual Assessment of Thermal Affordance (VATA) & \\
      \midrule
      \textbf{\textit{Microclimate Inference}} & \multirow{2}{=}{Which street view image do you perceive exhibits a higher outdoor temperature / sunlight intensity / humidity inference / wind speed inference?} \\
      Temperature Intensity / Sunshine Intensity / Humidity Inference / Wind Speed Inference & \\
      \midrule
      \textbf{\textit{Environmental Evaluation}} & \multirow{2}{=}{Which street view image do you think showcases higher (more) traffic flow / greenery rate / shading areas / construction material comfort?} \\
      Traffic Flow / Greenery Rate / Shading Area / Construction Material Comfort & \\
      \midrule
      \textbf{\textit{Design Quality}} & \multirow{3}{=}{Which street view image stands out to you as a more impressive place / enclosed space / accommodating for human scale / transparent space / complex environment?} \\
      Imageability / Enclosure / Human-Scale / Transparency / Complexity & \\
       & \\
      \midrule
      \textbf{\textit{Evoked Emotion}} & \multirow{2}{=}{Which street view image do you feel evokes a more safe / beautiful / lively / wealthy / boring / depressing atmosphere?} \\
      Safe / Beautiful / Lively / Wealthy / Boring / Depressing & \\
      \bottomrule
  \end{tabularx}
  \end{table}

\clearpage
\section{Quarterly street-level SHR maps}
\label{appendix_shr_maps}

\begin{figure}[H]
\centering
\includegraphics[width=\textwidth]{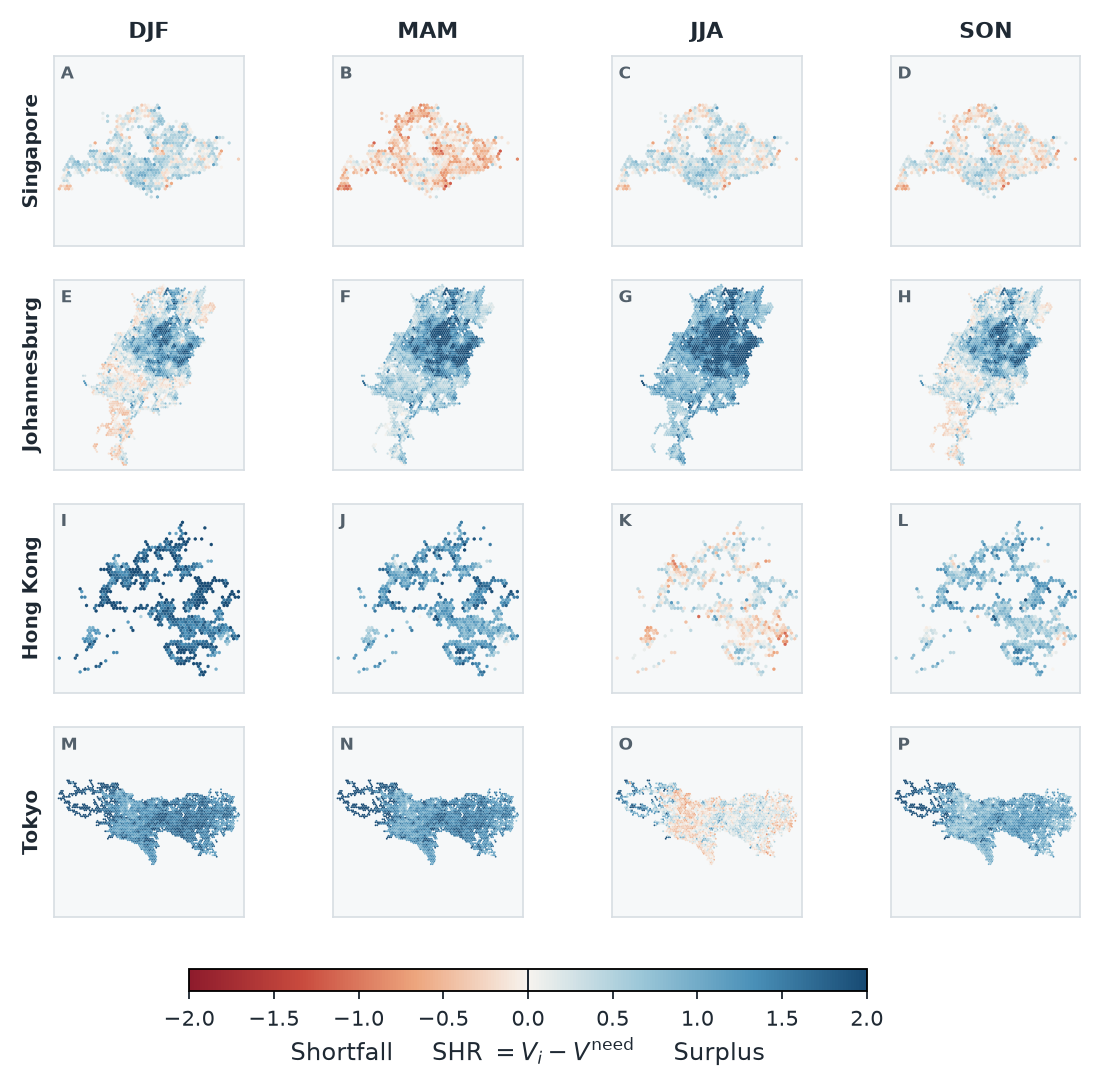}
\caption{Quarterly SHR for Singapore, Johannesburg, Hong Kong, and Tokyo.}
\label{fig:shr-q-a}
\end{figure}

\begin{figure}[H]
\centering
\includegraphics[width=\textwidth]{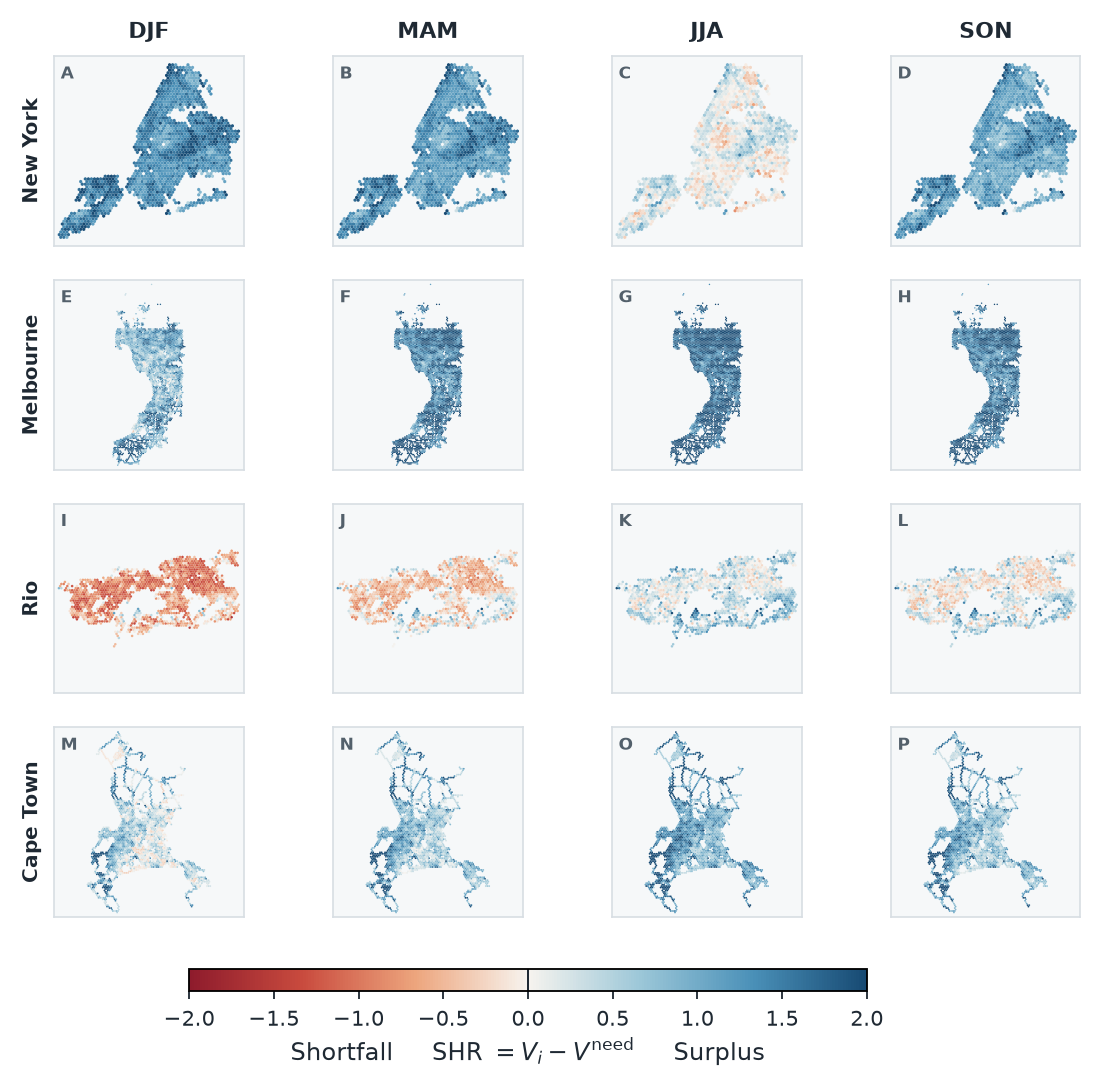}
\caption{Quarterly SHR for New York, Melbourne, Rio, and Cape Town.}
\label{fig:shr-q-b}
\end{figure}

Figures~\ref{fig:shr-q-a}--\ref{fig:shr-q-b} map $V_i-V^\mathrm{need}_{c,t}$ for DJF, MAM, JJA, and SON on the same 800\,m hexes and colour scale as Figure~\ref{fig:smaps}. Winter panels in temperate cities remain largely blue because open-sun demand is near zero; highland Johannesburg now shows summer (DJF) demand under the radiation-aware proxy. Singapore barely changes colour across quarters; Rio flips from red in DJF to surplus in JJA.

\clearpage
\section{Simple-indicator baselines and capture dates}
\label{appendix_baselines}
\begin{figure}[H]
\centering
\includegraphics[width=\textwidth]{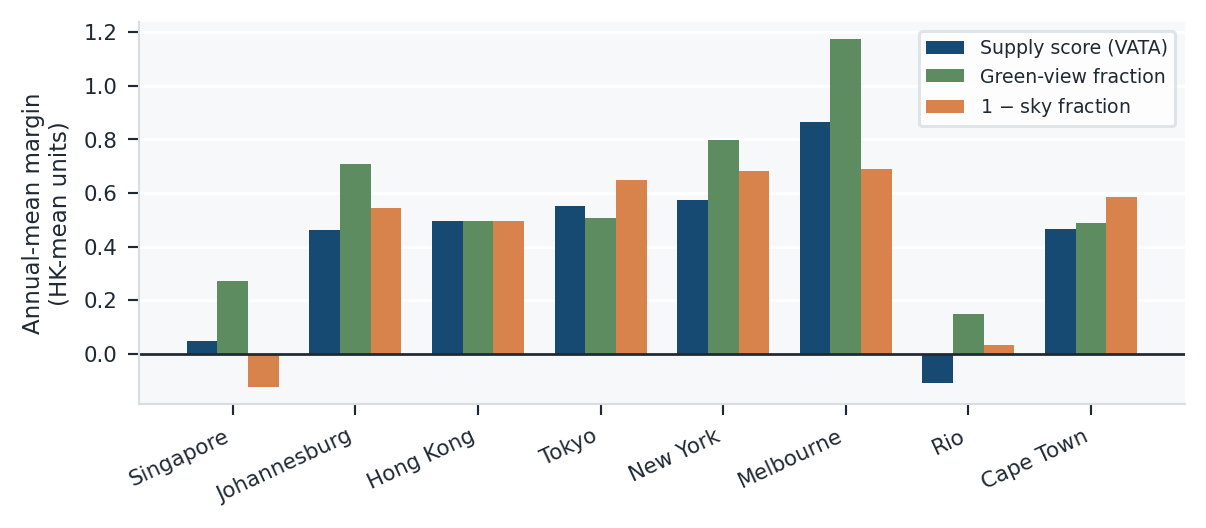}
\caption{Annual-mean margin by indicator, in units of each indicator's Hong Kong mean. Hong Kong is equal by construction.}
\label{fig:baselines_city}
\end{figure}

Green-view fraction (Cityscapes vegetation) and one minus sky fraction, a crude shade proxy, replace the supply score in Eq.~\eqref{eq:shr} with the same Hong Kong summer anchor. Margins are divided by each indicator's Hong Kong mean so that the three are comparable; Hong Kong is therefore identical by construction. The city ranking is stable across indicators, but the tropical signs are not (Figure~\ref{fig:baselines_city}, Table~\ref{tab:baselines}); main-text Figure~\ref{fig:baselines} shows that agreement weakens further at street level. Capture dates (Table~\ref{tab:capture}) show that most views are recent, but that 47--60\% of views in Tokyo, Johannesburg, Hong Kong, and Cape Town were taken in cool months. Where canopy is deciduous, this biases supply downward relative to summer.

\begin{table}[H]
\caption{Simple visual indicators through the same Hong Kong summer calibration. Margin: annual-mean SHR divided by the Hong Kong mean of that indicator. Months: months with negative SHR. $\rho$: Spearman correlation of hex means with the supply score.}
\label{tab:baselines}
\centering
\scriptsize
\setlength{\tabcolsep}{3.2pt}
\begin{tabular}{l c c c c c c c c}
\toprule
& \multicolumn{2}{c}{\textbf{Supply score}} & \multicolumn{3}{c}{\textbf{Green view}} & \multicolumn{3}{c}{\textbf{1 $-$ sky fraction}} \\
\cmidrule(lr){2-3}\cmidrule(lr){4-6}\cmidrule(lr){7-9}
\textbf{City} & Margin & Months & Margin & Months & $\rho$ & Margin & Months & $\rho$ \\
\midrule
Melbourne & $+0.87$ & 0 & $+1.17$ & 0 & 0.40 & $+0.69$ & 0 & 0.42 \\
New York & $+0.57$ & 1 & $+0.80$ & 0 & 0.50 & $+0.68$ & 1 & 0.54 \\
Tokyo & $+0.55$ & 2 & $+0.51$ & 2 & 0.50 & $+0.65$ & 1 & 0.63 \\
Hong Kong & $+0.50$ & 3 & $+0.50$ & 3 & 0.55 & $+0.50$ & 3 & 0.33 \\
Cape Town & $+0.47$ & 0 & $+0.49$ & 0 & 0.50 & $+0.59$ & 0 & 0.50 \\
Johannesburg & $+0.46$ & 0 & $+0.71$ & 0 & 0.69 & $+0.54$ & 0 & 0.73 \\
Singapore & $+0.05$ & 4 & $+0.27$ & 0 & 0.54 & $-0.12$ & 10 & 0.54 \\
Rio de Janeiro & $-0.11$ & 5 & $+0.15$ & 4 & 0.56 & $+0.03$ & 5 & 0.44 \\
\bottomrule
\end{tabular}
\end{table}

\begin{table}[H]
\caption{Image capture dates from Street View metadata. Warm quarter: JJA north, DJF south. Cool months: November--March north, May--September south, when deciduous canopy may be thin.}
\label{tab:capture}
\centering
\scriptsize
\begin{tabular}{l r c c c c c}
\toprule
\textbf{City} & \textbf{$n$} & \textbf{Year p10} & \textbf{Median year} & \textbf{Year p90} & \textbf{Warm quarter} & \textbf{Cool months} \\
\midrule
Melbourne & 226{,}546 & 2018 & 2022 & 2025 & 0.31 & 0.41 \\
New York & 54{,}377 & 2014 & 2022 & 2024 & 0.38 & 0.20 \\
Tokyo & 175{,}515 & 2019 & 2024 & 2025 & 0.17 & 0.47 \\
Hong Kong & 16{,}955 & 2022 & 2024 & 2024 & 0.12 & 0.60 \\
Cape Town & 169{,}843 & 2022 & 2024 & 2025 & 0.19 & 0.53 \\
Johannesburg & 172{,}225 & 2023 & 2025 & 2025 & 0.18 & 0.60 \\
Singapore & 21{,}772 & 2019 & 2024 & 2025 & 0.57 & 0.30 \\
Rio de Janeiro & 55{,}233 & 2016 & 2024 & 2025 & 0.23 & 0.49 \\
\bottomrule
\end{tabular}
\end{table}

\section{Climate-conditioning implementation notes}
\label{appendix_climate}
Notebooks \texttt{code\_1}--\texttt{code\_5} in the repository (\url{https://github.com/Sijie-Yang/Heat-Resilience-In-Sight}) recompute the panel, hourly UTCI climatology, SHR, hex maps, calibration sensitivity, and input-domain diagnostics. Modules \texttt{scripts.baselines}, \texttt{scripts.baseline\_figures}, and \texttt{scripts.planning} recompute the simple-indicator baselines, the capture-date table, the baseline figure, and the planning-strategy map. UTCI and SolarCal are \texttt{pythermalcomfort} 3.8 with \texttt{limit\_inputs=False}; solar position uses \texttt{pysolar}. Open-Meteo ERA5-Land hourly series (2015--2024) are cached under \texttt{data/climate\_cache/hourly\_v1/} with marker \texttt{hris\_cache=hourly\_v1}; older daily JSON files are never reused. For each hour we take simultaneous air temperature, relative humidity, 10\,m wind (clipped at $0.5$\,m\,s$^{-1}$), direct-normal irradiance, diffuse radiation, and shortwave radiation. Local-time hours 10:00--17:00 enter UTCI. Open-sun $T_\mathrm{mrt}=T_\mathrm{air}+\Delta T_\mathrm{mrt}$ for a standing pedestrian (solar absorptivity $0.7$, ground reflectance $0.2$, sky-view factor $1.0$, body exposure $0.50$, solar transmittance $1.0$, SHARP $90^\circ$). The shaded bound sets $T_\mathrm{mrt}=T_\mathrm{air}$. Warming tests add $1.5$ or $2.5\,^\circ$C to both $T_\mathrm{air}$ and $T_\mathrm{mrt}$ while holding relative humidity, wind, and $\Delta T_\mathrm{mrt}$ fixed. Daily UTCI is the daytime maximum; demand is the monthly mean of $\max(U-26,0)$. Annual values are arithmetic means of the 12 monthly values; annual inadequacy is the corresponding mean of monthly fractions $\Pr(V_i<V^{\rm need}_{c,m})$. Calibration constants are written to \texttt{data/outputs/calibration.json}: reference Hong Kong JJA, $\bar V_\mathrm{HK}=1.732$, $\bar D_\mathrm{HK,JJA}=7.991$, $U_0=26\,^\circ\mathrm{C}$. Regular hexes are pointy-top with 800\,m neighbour spacing in a local metre frame.

\section{Calibration robustness and input-domain diagnostics}
\label{appendix_robustness}
\begin{figure}[H]
\centering
\includegraphics[width=\textwidth]{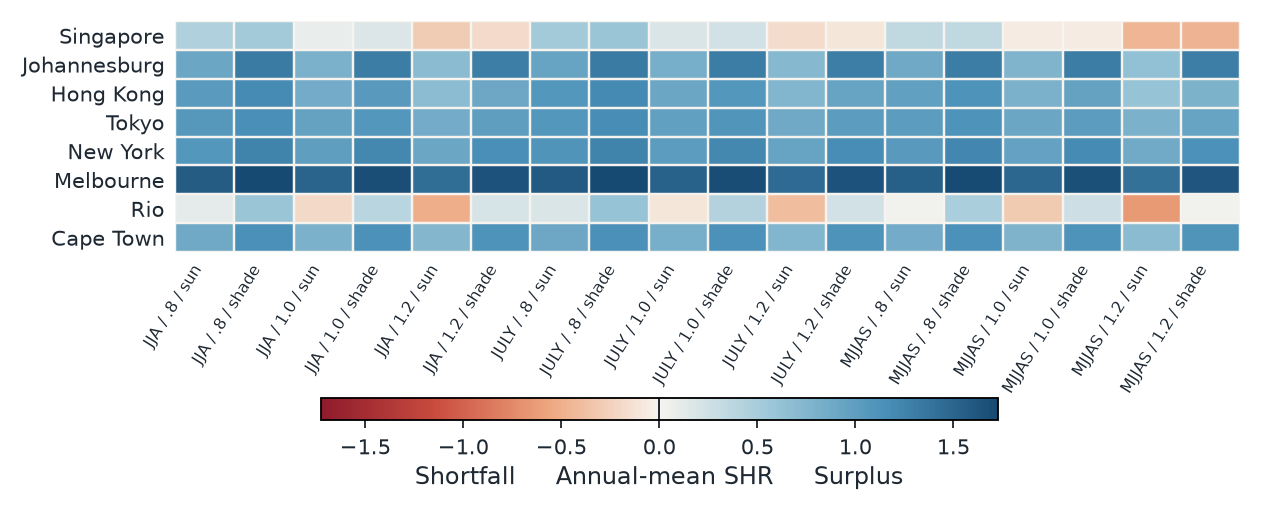}
\caption{Annual SHR across 18 calibration variants. Red: deficit; blue: surplus.}
\label{fig:robust}
\end{figure}

The Hong Kong summer anchor is normative. We recompute annual SHR for 18 variants: Hong Kong windows July, JJA, and May--September; slopes $0.8$, $1.0$, and $1.2$; and open-sun versus shaded demand. Figure~\ref{fig:robust} and Table~\ref{tab:sign} summarise the outcomes. Melbourne, Johannesburg, Cape Town, Tokyo, New York, and Hong Kong remain in annual surplus in every variant. Singapore and Rio change sign. Open-sun rank Spearman correlations versus the baseline are $0.93$--$1.00$; shaded ranks fall to about $0.67$ because removing the radiation increment flattens demand contrasts. We report this instability rather than selecting a favourable case.

\begin{table}[H]
\caption{Sign stability of annual SHR across 18 calibration variants.}
\label{tab:sign}
\centering
\scriptsize
\begin{tabular}{l c c c c}
\toprule
\textbf{City} & \textbf{Sign-stable} & \textbf{Always surplus} & \textbf{Min SHR} & \textbf{Max SHR} \\
\midrule
Singapore & no & no & $-0.46$ & $+0.59$ \\
Johannesburg & yes & yes & $+0.64$ & $+1.31$ \\
Hong Kong & yes & yes & $+0.61$ & $+1.20$ \\
Tokyo & yes & yes & $+0.81$ & $+1.16$ \\
New York & yes & yes & $+0.87$ & $+1.25$ \\
Melbourne & yes & yes & $+1.40$ & $+1.73$ \\
Rio de Janeiro & no & no & $-0.64$ & $+0.61$ \\
Cape Town & yes & yes & $+0.69$ & $+1.14$ \\
\bottomrule
\end{tabular}
\end{table}

No non-Singapore comfort labels exist, so the eight-city maps are an application of a Singapore-trained score. Table~\ref{tab:domain} diagnoses input-domain shift on the 59 pre-model image features. Relative to Singapore, we report the share of views whose 10-component PCA distance exceeds Singapore's 95th percentile (5\% in Singapore by construction). Johannesburg ($30\%$) and Cape Town ($32\%$) shift most; the other cities fall between $16\%$ and $21\%$. Prediction saturation near $0$ or $5$ is negligible (one Tokyo view slightly exceeds $5$). These fractions describe image-feature shift, not external validity of VATA labels.

\begin{table}[H]
\caption{Input-domain shift on 59 pre-model features relative to Singapore.}
\label{tab:domain}
\centering
\scriptsize
\begin{tabular}{l r c c}
\toprule
\textbf{City} & \textbf{$n$} & \textbf{PCA-above-p95} & \textbf{Mean PCA distance} \\
\midrule
Singapore & 21{,}772 & 0.05 & 4.76 \\
Johannesburg & 172{,}225 & 0.30 & 7.34 \\
Hong Kong & 16{,}955 & 0.21 & 6.96 \\
Tokyo & 175{,}515 & 0.19 & 6.98 \\
New York & 54{,}377 & 0.16 & 6.32 \\
Melbourne & 226{,}546 & 0.17 & 6.63 \\
Rio de Janeiro & 55{,}233 & 0.16 & 6.34 \\
Cape Town & 169{,}843 & 0.32 & 7.33 \\
\bottomrule
\end{tabular}
\end{table}

\end{document}